\documentclass{aa}  
\usepackage{natbib}

\usepackage{graphicx}
\usepackage{xcolor}
\usepackage{txfonts}
\usepackage{lipsum}
\usepackage{booktabs}
\usepackage{multirow}
\usepackage{subcaption}         % necessary for continued figures, example in section 3
\usepackage{lscape}             % to rotate a single page table, example in appendix.
\usepackage{placeins}           % useful with \FloatBarrier, to keep 
\newcommand{\cahk}{Ca \scriptsize{\uppercase\expandafter{\romannumeral2}} \normalsize H$\&$K }
\newcommand{\cai}{Ca \scriptsize{\uppercase\expandafter{\romannumeral1}} \normalsize }
\newcommand{\caii}{Ca \scriptsize{\uppercase\expandafter{\romannumeral2}} \normalsize }
\newcommand{\caiii}{Ca 
\scriptsize{\uppercase\expandafter{\romannumeral2}} \normalsize Triplet }                           
\begin{document}

%%%%%%%%%%%%%%%%%%%%%%%%%%%%%%%%%%%%%%%%
% if you use custom commands in your title,
% ensure to check your title when submitting!
%%%%%%%%%%%%%%%%%%%%%%%%%%%%%%%%%%%%%%%%
\title{Evolution of Ca 
\large{\uppercase\expandafter{\romannumeral2}} \LARGE Triplet Activity in Solar Twins from \emph{Gaia} DR4 RVS Mean Spectra}
    %\title{Evolution of Stellar Activity and Habitable Zone (EATEN).V. Chronology of Solar Twin Magnetic Activity}
    
   %\subtitle{Evolution of \ca lines}

%%%%%%%%%%%%%%%%%%%%%%%%%%%%%%%%%%%%%%%%
% Please separate each author with the \and command
%
% Use the \corrauth to provide the corresponding
% author address. It will be automatically inserted as 
% footnote in the PDF output.
%
% Please DO NOT include ORCIDs next to author names.
% Instead, please provide an active address for each coauthor:
% it will be automatically extracted by EDPS editorial system, 
% and co-authors will be be able to authenticate their ORCID.
%
% Only authenticated ORCIDs will be taken into account.
% ORCIDs included here will be removed.
%%%%%%%%%%%%%%%%%%%%%%%%%%%%%%%%%%%%%%%%

   \author{Henggeng Han\inst{1}\email{hghan@nao.cas.cn}      % use \corrauth for the corresponding author
        \and Song Wang\inst{1,3}\corrauth{songw@bao.ac.cn}%\email{fab@nestor-edp.org}\fnmsep\thanks{NASA fellow (shows the usage of elements in the author field)}
        \and Xue Li\inst{2}\email{lixue25@ucas.ac.cn}
        \and Chuanjie Zheng\inst{2}\email{zhengchuanjie@ucas.ac.cn}
        \and Zhenxuan Liao\inst{5}\email{liaozhenxuan@fjsmu.edu.cn}
        \and Xinlin Zhao\inst{6}\email{xlzhao@cqu.edu.cn}
        \and Jifeng Liu\inst{1,2,4}\email{jfliu@nao.cas.cn}}

   \institute{National Astronomical Observatories, Chinese Academy of Sciences, Beijing 100101, People's Republic of China
   \and School of Astronomy and Space Science, University of Chinese Academy of Sciences, Beijing 100049, People's Republic of China
   \and Institute for Frontiers in Astronomy and Astrophysics, Beijing Normal University, Beijing, 102206, People's Republic of China
   \and New Cornerstone Science Laboratory, National Astronomical Observatories, Chinese Academy of Sciences, Beijing, 100012, People's Republic of China
    \and School of Information Engineering, Sanming University, Jingdong Road 25, Sanming 365004, Fujian Province, People's Republic of China
    \and Department of Physics and Chongqing Key Laboratory for Strongly Coupled Physics, Chongqing University, Chongqing 401331, People’s Republic of China}
   \date{Received September 30, 20XX}

% \abstract{}{}{}{}{}
% 5 {} token are mandatory
 
  \abstract{Weakened magnetic braking, the reduced efficiency of angular-momentum loss in old solar-type stars, has been inferred from rotation period measurements, yet whether it also leaves an imprint on the magnetic activity--age relation is unclear. Because magnetic activity is driven by stellar dynamo, which is closely related to rotation, a change of the braking efficiency may be reflected in the way activity decays with age. To test this, we construct a homogeneous sample of 6594 solar twins from publicly available \emph{Gaia} DR4 Radial Velocity Spectrometer (RVS) spectra and measure the activity level ($R_{\rm{Ca, 8542}}^{'}$) of the core of the \caii $\lambda\lambda \, 8542$ line. We model the $R_{\rm{Ca,8542}}^{'}$--age relations with a single power law and with a piecewise linear model, each including a metallicity term, since stars with different metallicity show distinct activity at a given age. The piecewise model yields knee at 2.44 Gyr, close to the age interval of 2.6--3.7 Gyr in which weakened magnetic braking is expected to set in for solar-type stars. However, a comparison based on the Bayesian information criterion strongly favours the single power law, which predicts a relation almost indistinguishable from that of the piecewise model. We therefore conclude that a simple power law is sufficient to describe the evolution of chromospheric activity of solar twins, and that no clear imprint of weakened magnetic braking phase is identified in the activity--age relation with the present sample.}

   %{Optional, leave empty if necessary.  The heading “Context” is used when needed to
%give background information on the research conducted in the paper}
   %{Mandatory. The objectives of the paper are defined here.} 
   %{Mandatory. The methods of the investigation are outlined here}
   %{Mandatory. The results are summarized here.}
   %{Optional, leave empty if necessary.  “Conclusions” can be used to
%explicit the general conclusions that can be drawn from the paper.}

   \titlerunning{Evolution of \caiii }
   \authorrunning{Han et al.}
   \maketitle
   \nolinenumbers

%%%%%%%%%%%%%%%%%%%%%%%%%%%%%%%%%%%%%%%%%%%%%%%%%%%%%%%%%%%%%%
\section{Introduction}
\label{sec:intro}
Stars gradually spin down owing to magnetised stellar winds \citep{1988ApJ...333..236K}. Consequently, the stellar rotation period can serve as an indicator of stellar age, a technique known as gyrochronology \citep{2003ApJ...586..464B}. Later on, \citet{2015Natur.517..589M} extended this framework to stellar ages of roughly 2.5 Gyr. This uniform picture, however, has been challenged by subsequent observations. For example, \citet{2016Natur.529..181V} found that old field stars, i.e., stars older than $\sim$4 Gyr, rotate faster than predicted, suggesting a weakened magnetic braking scenario. The transition to the weakened magnetic braking phase was subsequently placed between 2.6 and 3.7 Gyr in other studies \citep{2022ApJ...933L..17M}, and was attributed to a change in the morphology of the magnetic field. Meanwhile, observations of open clusters show that the spin-down of stars stalls at ages that depend on stellar type \citep{2018ApJ...862...33A, 2019ApJ...879...49C, 2020ApJ...904..140C}; this behaviour may be due to the core--envelope coupling process \citep[e.g.][]{2020A&A...636A..76S}.

Since the rotation rate is the regulator of the stellar dynamo, the rotational history of a star is expected to be imprinted on the evolution of its magnetic activity. Activity reveals itself in a variety of indicators, including spot-induced photometric modulation, flares, chromospheric emission lines, and ultraviolet and X-ray emission \citep[e.g.,][]{2008ApJ...687.1264M, 2011ApJ...743...48W, 2017ApJ...834...85N, 2024ApJ...966...69L, 2026SCPMA..6989511W, 2026arXiv260824196H}, and the resulting activity--age relation has long been exploited as an age diagnostic. In the pioneering study of \citet{1972ApJ...171..565S}, the decay of the \caii H and K emission was described by a single power law, $t^{-1/2}$, which is the same law that governs rotational braking and lithium depletion. This Skumanich-type description, or closely related forms of it, has been proposed by many later studies \citep[e.g.,][]{1991ApJ...375..722S, 2018A&A...619A..73L, 2025ApJ...983L..31C}.

A number of studies, however, reported systematic deviations from a single power law. A series of studies instead advocated an ``L-shaped'' relation, in which the activity level drops rapidly for stars younger than 1--2 Gyr and then remains nearly constant for a long time \citep{2004A&A...426.1021P, 2009A&A...499L...9P, 2013A&A...551L...8P}. \cite{2008ApJ...687.1264M} and \citet{2019ApJ...887...84Z} preferred third- and second-order polynomials, respectively. \cite{2025ApJS..280...13W} reported that the activity level stops declining beyond a certain age in a large sample with data-driven ages. In addition, stars of different spectral types appear to follow different relations \citep{2024ApJS..271...19Y, 2025MNRAS.542.2431L, 2026ApJS..283...32H, 2026ApJS..286...71L, 2026ApJ..1011..168Z}. 

Meanwhile, previous activity--age relation does not clearly show evidence for particular evolutionary phases of stellar rotation, such as a weakened magnetic braking phase. For the solar like star $\rho$ CrB, \citet{2021ApJ...921..122M} found that the rotation period decreased much more slowly beyond middle age, whereas the chromospheric activity continues to decline steadily, indicating that evolution of rotation and activity is not coupled. In contrast, assuming the two parameters are coupled,  \cite{2018A&A...619A..73L} suggested that the activity--age relation follows the classical Skumanich-type decay and there is no evidence of the weakened braking signature. Studies of the rotation--activity relation suggest that this relation itself consists of several regimes, which can be associated with different stages of the rotational evolution and of the internal coupling between the core and the envelope \citep{2025A&A...699A.251Y, 2026ApJ..1000..208H}. A change in the braking efficiency and in the field topology would then be expected to leave an imprint on the way activity decays with age. It remains an open question whether the weakened magnetic braking phase is reflected in the activity--age relation and whether this relation therefore departs from a single power law.

Answering this question requires a sample in which the effects of stellar parameters are removed, so that any structure in the activity–age relation can be attributed to evolution rather than to a mixture of stellar types. Solar twins, whose atmospheric parameters and chemical composition closely match those of the Sun, provide such a sample. \cite{2026A&A...707A.260T} recently compiled a large catalogue of solar twins from \emph{Gaia} DR3 GSP-Spec data, in which effective temperature ($T_{\rm{eff}}$), surface gravity ($\log g$), and metallicity ([M/H]) are confined to narrow ranges around the solar values and additional cuts in the colour--magnitude diagram have been applied. Using this sample, we systematically investigate the evolutionary history of stellar magnetic activity for solar twins, aming to test whether the decay rate of activity changes at a characteristic age, and whether such a change can be associated with the onset of weakened magnetic braking. The paper is organised as follows: in Section \ref{sec:data} we describe the data reduction process. We discuss our results in Section \ref{sec:res}. A brief summary is given in Section \ref{sec:sum}.

\section{Data Reduction}
\label{sec:data}
\subsection{Sample construction}
\begin{figure}
\includegraphics[width=0.45\textwidth]{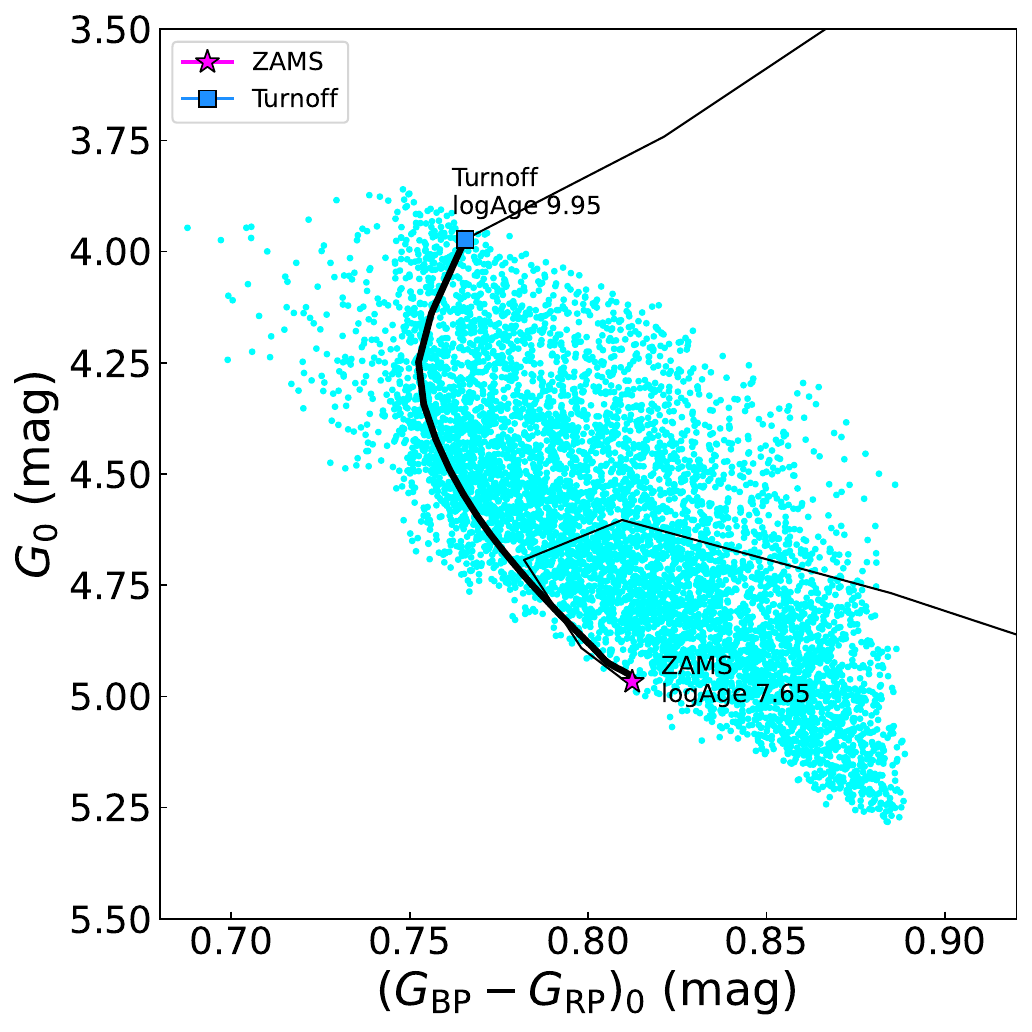}
\caption{Colour--magnitude diagram of the sample. The cyan points are our solar twins, and the black curve is the evolutionary track extracted from the MESA Isochrones and Stellar Tracks \citep{2016ApJS..222....8D, 2016ApJ...823..102C, 2026ApJS..283...64D, 2026ApJS..283...41B}. The magenta star and the blue square mark the ZAMS and the turnoff, respectively.}
\label{track.fig}
\end{figure}

In this work, we use the catalogue of \citet{2026A&A...707A.260T}, which contains 6594 solar twins identified using \emph{Gaia} and 2MASS observations. The authors determine ages using a Bayesian isochrone-projection method with PARSEC isochrones. For each star, they combine observed $T_{\rm{eff}}$, [M/H], and one of surface gravity $\log g$, $M_{\rm{G}}$ or $M_{\rm{K_{s}}}$, then weight isochrone grid points by a Gaussian likelihood with flat priors to obtain a discrete posterior for age. Stellar parameters including $T_{\rm{eff}}$, $\log g$, and [M/H] are taken from their catalogue, i.e. from the GSP-Spec catalogue, with $\log g$ and [M/H] calibrated by the authors. We show the colour--magnitude diagram of our sample in Figure ~\ref{track.fig}. The solar-twin sample is defined by parameter-space cuts around the solar values, namely $\pm$ 200 K in $T_{\rm{eff}}$, $\pm$0.2 in $\log g$, and $\pm$0.1 in [M/H]. These cuts ensure that the selected stars are close enough to the Sun for reliable differential analysis and isochrone-based age dating, while being broader than the typical parameter uncertainties of the sample.

Additional quality and parameter-space cuts were applied to remove unreliable objects: GSP-Spec quality and fit-quality flags, astrometric and binarity indicators, and selections in the $T_{\rm{eff}}$--$\log g$, $T_{\rm{eff}}$--$M_{\rm{G}}$, $T_{\rm{eff}}$--$M_{\rm{Ks}}$, and $T_{\rm{eff}}$--$(J-K_{\rm{s}})_{0}$ planes (see Fig.~1 of \citealp{2026A&A...707A.260T} for more details). The absolute-magnitude and colour cuts are intended to reject stars with poor parallaxes, unreliable $\log g$, poor 2MASS photometry, or binarity, which would otherwise bias the ages.  Here we adopted the final catalogue and its selection criteria as summarized above. We collected the corresponding RVS mean spectra with a resolution of $\sim$11,500 from \emph{Gaia} Data Release 4 \citep{2026arXiv261205093S}.

\subsection{Equivalent width}

The \caiii lines are centred at 8500.35 \AA\ (the $\lambda\lambda \,$8498 line), 8544.44 \AA\ (the $\lambda\lambda \,$8542 line), and 8664.52 \AA\ (the $\lambda\lambda \,$8662 line), respectively. 
The $\lambda\lambda$\,8542 line was first identified as the most promising chromospheric indicator among the \caiii lines by \citet{1979ApJS...41..481L}, who used the plage models of \citet{1974SoPh...39...49S}, measured the line profiles of many late-type stars at different activity levels. Combining high-resolution spectra with theoretical models, they demonstrated that the core of the $\lambda\lambda$\,8542 line is the most sensitive to non-photospheric, chromospheric emission among the three lines of the triplet. The same conclusion was later reinforced by \citet{2017A&A...605A.113M}, who compiled a large set of 2274 \caiii spectra spanning different spectral types and showed that among the three lines, the $\lambda\lambda \,$8542 line exhibits the strongest correlation with the \caii H and K lines and is the most sensitive to stellar activity.
%by comparing the triplet with \cahk, provided the empirical relations that convert the \caiii measurements into the common activity indices. 
%\cite{2005A&A...430..669A} performed detailed non-LTE calculations of the triplet and showed that, although the wings of the lines are formed essentially in the photosphere, the cores are shaped primarily by chromospheric conditions. 
Further observational support for the sensitivity of these lines came from the superflare-star survey of \citet{2015PASJ...67...33N}, who measured chromospheric activity from the \caiii, together with rotation and starspots, in solar-type flaring stars.

\begin{figure}
\includegraphics[width=0.45\textwidth]{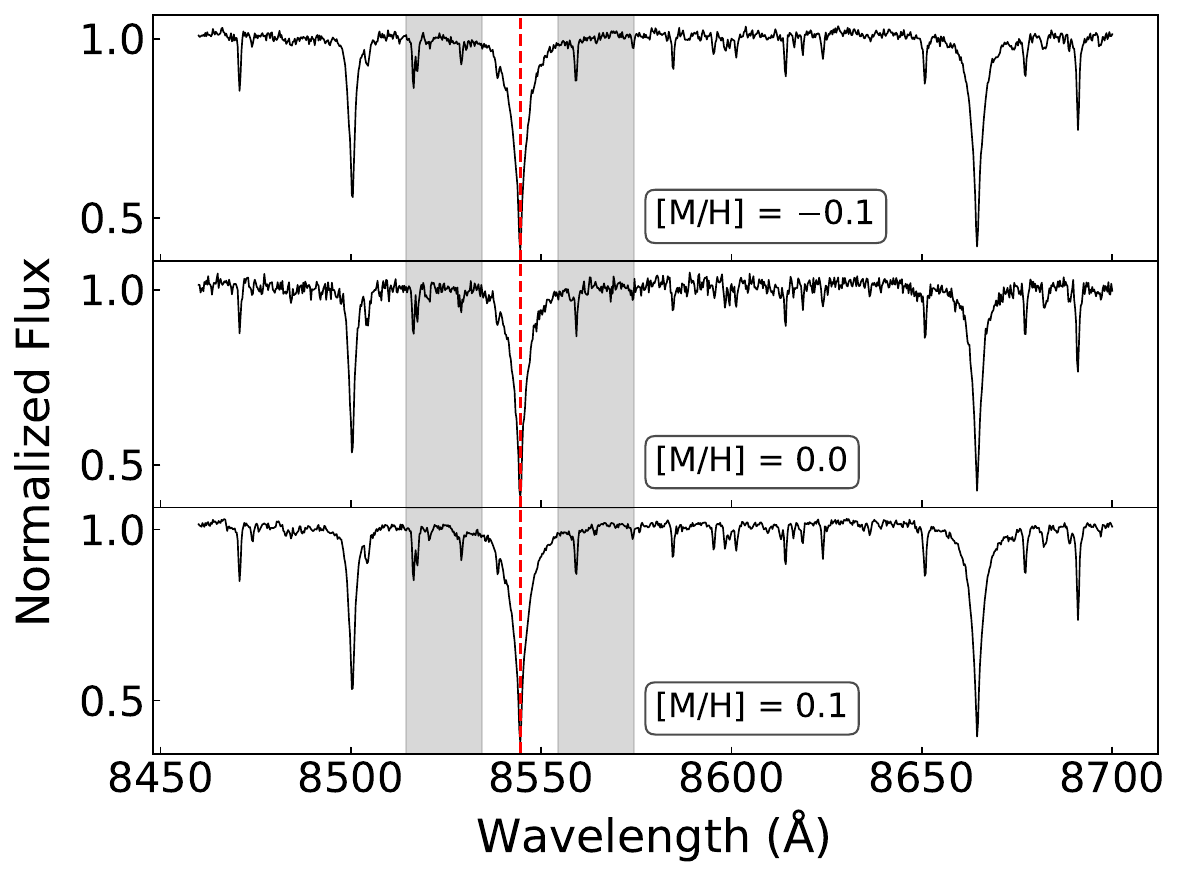}
\caption{Examples of \emph{Gaia} RVS spectra with different metallicities. The grey shaded areas mark the continua used in the calculation of $EW_{\rm{Ca, 8542}}$ while the red dashed line marks the centre of the $\lambda\lambda \,8542$ line.}
\label{spectra.fig}
\end{figure}

We calculated the equivalent width of the $\lambda\lambda \,$8542 line ($EW_{\rm{Ca, 8542}}$) as:
\begin{equation}
    EW_{\rm{Ca,8542}} = \int \frac{F_{\rm{\lambda}} - F_{\rm{c}}}{F_{\rm{c}}} \rm{d} \lambda.
\end{equation}
The cores of the \caiii lines are formed in the lower chromosphere, while the wings form in the photosphere \citep{1979ApJS...41..481L, 2005A&A...430..669A}. The cores are mainly controlled by collisional interaction and are thus sensitive to the local temperature structure. Non-local thermodynamic equilibrium (non-LTE) calculations show that the cores are shaped primarily by chromospheric conditions
%chromosphere affects primarily the line cores 
\citep{2005A&A...430..669A}. Therefore, in this work the integration interval is kept narrow, i.e., 1 \AA. $F_{\rm{c}}$ is the median flux of the pseudo-continua, which are 20 \AA\ wide and located 10 \AA\ on either side of the line centre (Fig. \ref{spectra.fig}). The uncertainties of the $EW$s were estimated from the flux errors. The stellar parameters, ages, and $EW$s are given in Table \ref{tab:table1}.

\subsection{Activity index $R_{\rm{Ca, 8542}}^{'}$}
\begin{figure}
\includegraphics[width=0.45\textwidth]{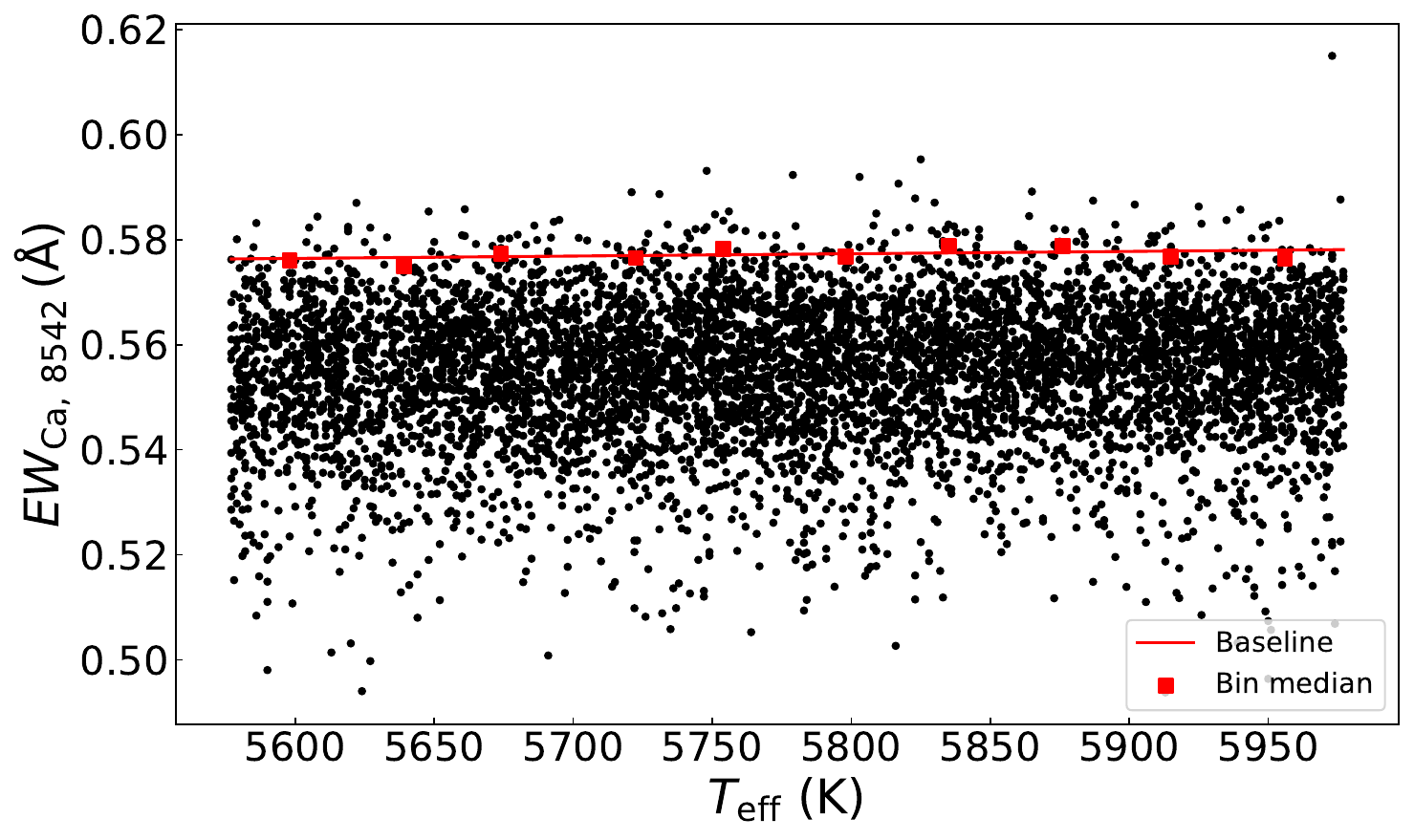}
\caption{$EW$--$T_{\rm{eff}}$ plane for the $\lambda\lambda \,8542$ line. The red line represents the fitted baseline. Red rectangles represent the binned median points corresponding to the 95th percentile of $EW_{\rm{Ca, 8542}}$ in each bin.}
\label{base.fig}
\end{figure}

Furthermore, to characterise the photospheric contribution, we fitted a baseline in the $EW_{\rm{Ca, 8542}}$--$T_{\rm{eff}}$ plane (Figure \ref{base.fig}).
The $EW_{\rm{Ca, 8542}}$--$T_{\rm eff}$ relation was divided into ten bins in $T_{\rm eff}$, spanning the full $T_{\rm eff}$ range of the sample. In each bin we computed the 95th percentile of the $EW_{\rm{Ca, 8542}}$ distribution, $p_{95}$, and selected the stars with $EW \ge p_{95}$. Then each bin was marked by the median $T_{\rm eff}$ and the median $EW_{\rm{Ca, 8542}}$, with a
standard error of the median $EW$ estimated as $\sigma_{\rm med} = \sqrt{\langle \sigma_{\rm obs}^{2} \rangle_{\rm}}/{\sqrt{n}}$, where $n$ is the number of stars in each bin and $\sigma_{\rm obs}$ is the $EW$ uncertainty of the individual stars. The basal photospheric reference of the line was obtained by a weighted least-squares fit of a linear function
\begin{equation}
    EW_{\rm base,8542}(T_{\rm eff}) = c_{0} + c_{1}\,T_{\rm eff}
\label{eq:base}
\end{equation}
with weights $1/\sigma_{\rm med}^{2}$. 

After that, the pure chromospheric contribution to $EW_{\rm{Ca,8542}}$ was calculated as:
\begin{equation}
    EW_{\rm{Ca,8542}}^{'} = EW_{\rm{Ca,8542}} - EW_{\rm{base,8542}}.
\end{equation}
The uncertainty of $EW_{\rm Ca,8542}^{'}$ includes the measurement error and the fitting error of the baseline: $\sigma_{EW_{\rm{Ca, 8542}}} = \sqrt{\sigma_{\rm obs}^{2} + \sigma_{\rm fit}^{2}}$.

%$\Delta EW_{\rm Ca,8542}^{'}$ ($EW_{\rm{Ca,8542}} - EW_{\rm{base,8542}}$)

We then converted $EW_{\rm{Ca,8542}}^{'}$ into normalised flux using the method of \citet{2004PASP..116.1105W}:
\begin{equation}
    R_{\rm{Ca,8542}}^{'} = \chi \times EW_{\rm{Ca,8542}}^{'},
\end{equation}
where $\chi = F_{\lambda\lambda \,8542}/{F_{\rm{bol}}}$. $F_{\rm{bol}} = \sigma T_{\rm{eff}}^{4}$, and $F_{\lambda\lambda \,8542}$ is the fitted continuum flux at 8544 \AA, estimated from the PHOENIX synthetic spectra \citep{2013A&A...553A...6H}. For each target, the PHOENIX spectrum corresponding to its closest stellar parameters was picked out. We calculated its continuum and used the flux at 8544 \AA \, as $F_{\lambda\lambda \,8542}$. The uncertainty of the normalised flux was obtained by
error propagation. All the $R_{\rm{Ca,8542}}^{'}$ values are given in Table \ref{tab:table1}.

\section{Results and Discussion}
\label{sec:res}
The most widely accepted description of the evolution of stellar magnetic activity is the Skumanich-type power law. In the pioneering study of \citet{1972ApJ...171..565S}, the decay of \caii emission, rotational spin-down, and the depletion of lithium were all described by a single $\sim t^{-1/2}$ power law (here $t$ is stellar age), establishing the canonical expectation that chromospheric activity decreases smoothly and continuously as magnetic braking proceeds. Such a model, or closely related forms of it, has been confirmed by many later studies \citep[e.g.,][]{1991ApJ...375..722S, 2018A&A...619A..73L, 2025ApJ...983L..31C}. Some other studies, nevertheless, preferred more complex models. \citet{2008ApJ...687.1264M} described the activity--age and rotation--age relations of solar-type dwarfs with a third-order polynomial, and \citet{2019ApJ...887...84Z} used a second-order polynomial for open clusters of known ages. \citet{2004A&A...426.1021P, 2009A&A...499L...9P, 2013A&A...551L...8P} advocated an ``L-shaped'' relation, in which the activity drops rapidly at young ages and then remains nearly constant for a long time. \citet{2025ApJS..280...13W} reported a flattening of the relation at old ages in a large sample with data-driven ages. Stars of different spectral types also appear to follow different relations \citep{2024ApJS..271...19Y, 2025MNRAS.542.2431L, 2026ApJS..283...32H}.

\begin{figure}
\includegraphics[width=0.47\textwidth]{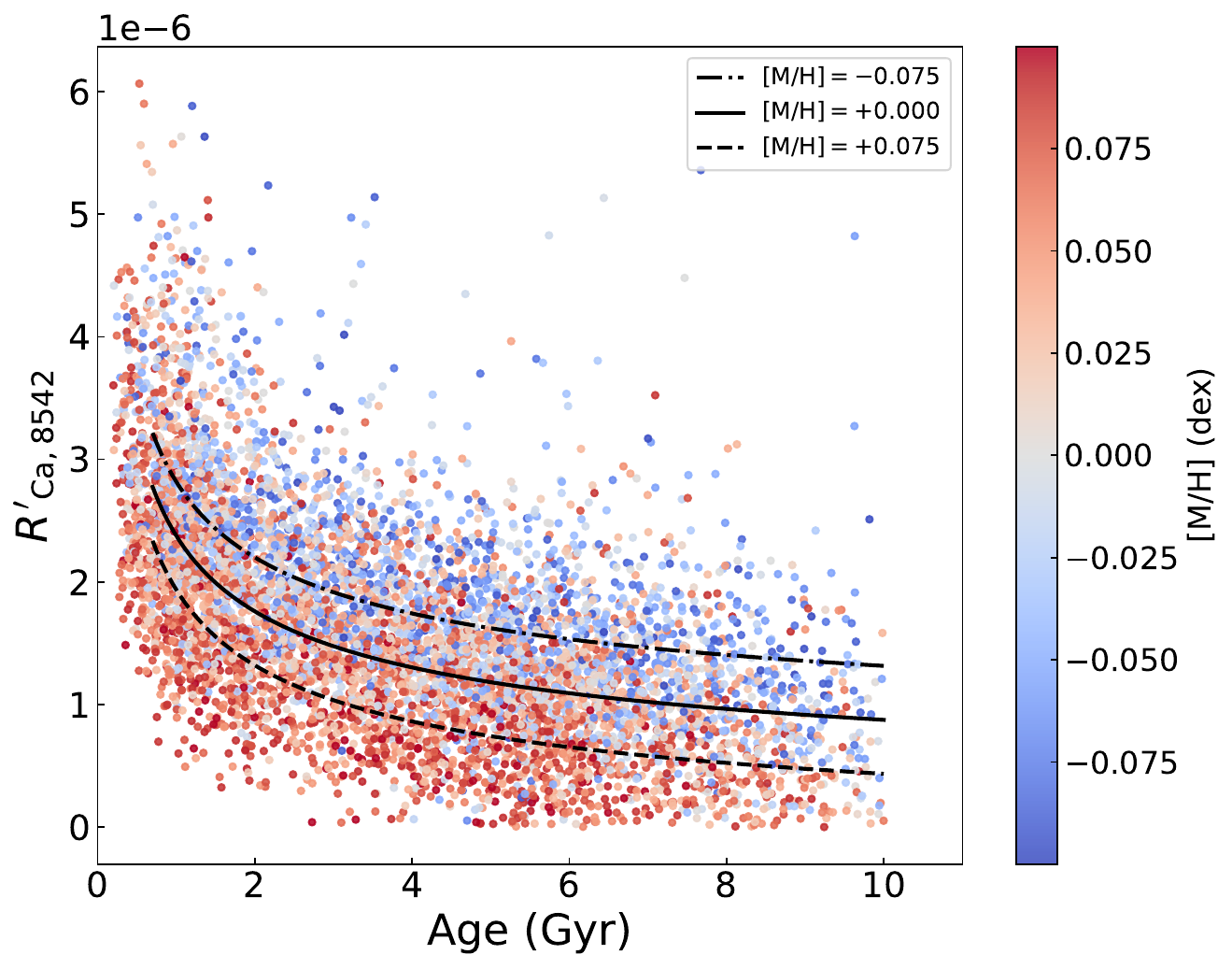}
\includegraphics[width=0.47\textwidth]{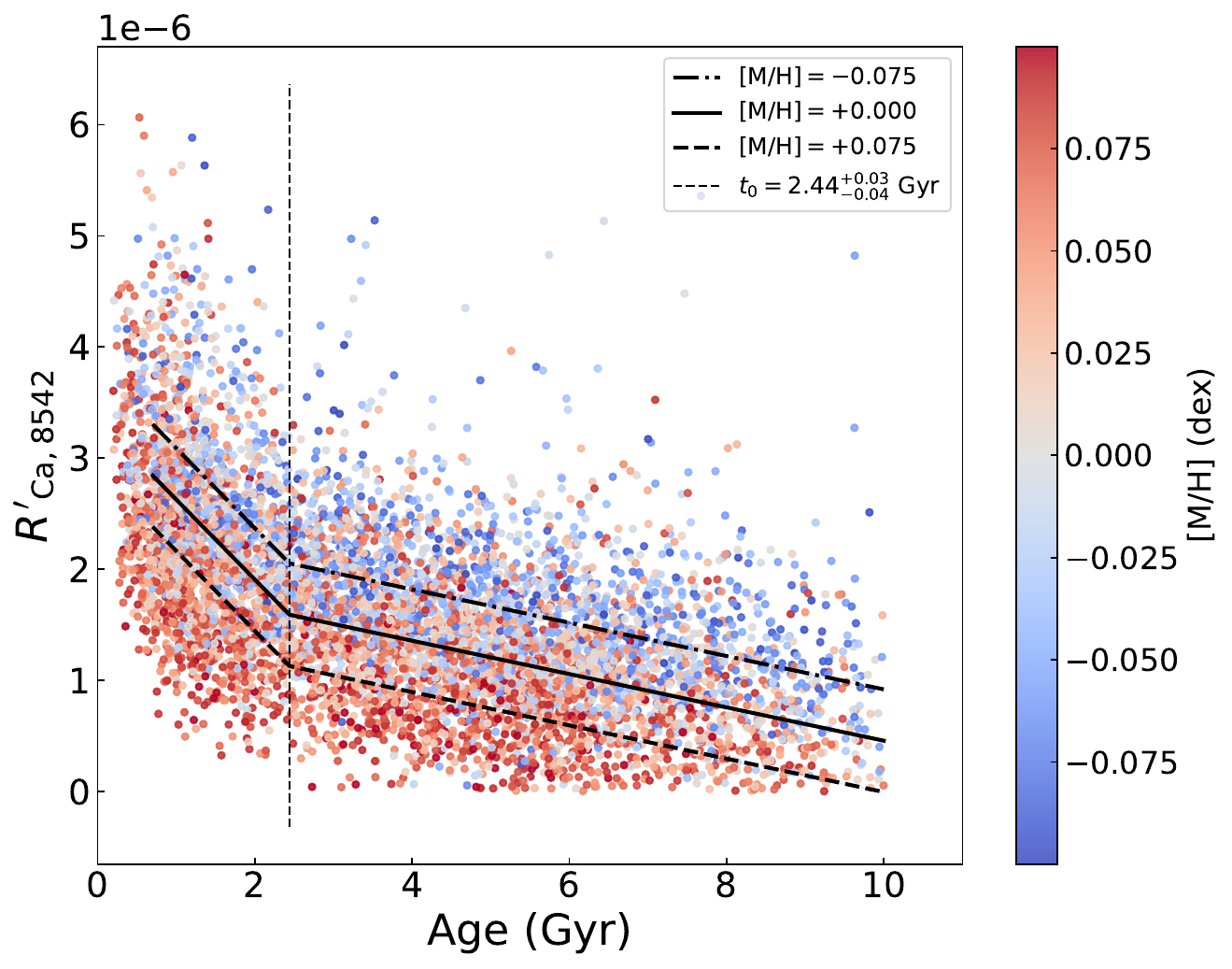}
\caption{$R_{\rm{Ca,8542}}^{'}$--age relation of the solar twins. Points are colour-coded by [M/H]. Upper panel: the best-fit power law including a metallicity term, drawn for [M/H] $=-0.075$, $0$, and $+0.075$ (dash-dotted, solid, and dashed curves, respectively). Bottom panel: same as the upper panel but for best-fit piecewise linear model, whose knee at $t_{0}=2.44$ Gyr is marked by the vertical dashed line.}
\label{rca.fig}
\end{figure}

\begin{figure}[h]
\includegraphics[width=0.45\textwidth]{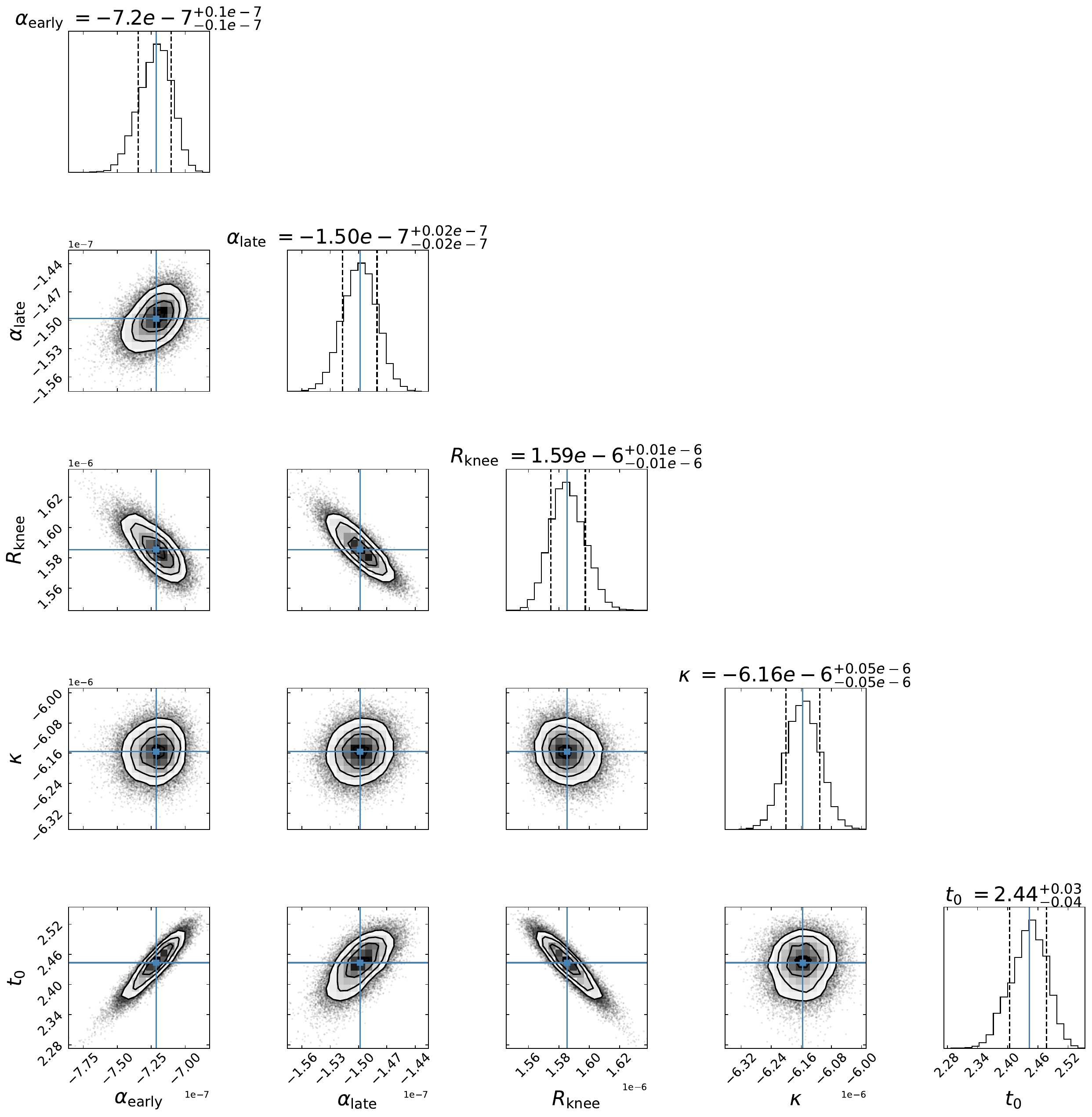}
\includegraphics[width=0.45\textwidth]{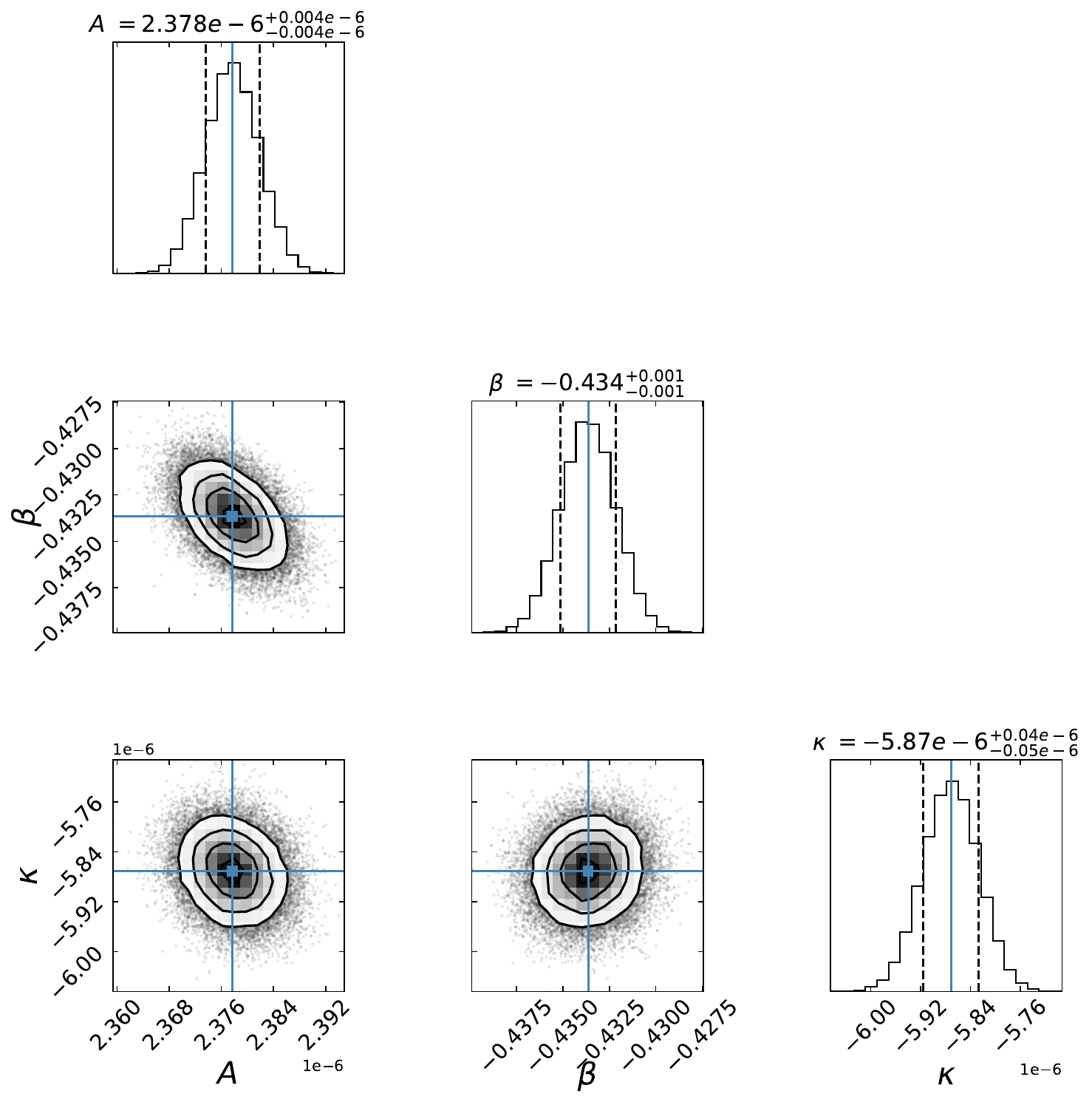}
\caption{Posterior probability distributions of the parameters of the piecewise model (upper panel). power-law model (bottom panel).}
\label{post_rca.fig}
\end{figure}

%\subsubsection{Metallicity effect on the relation}
Metallicity, however, is a potential source of systematic bias in activity indicators based on the \caii lines, and the problem concerns the H and K lines as much as the infrared triplet. \citet{1991ApJ...375..722S} noted that the shallower \caii line cores of metal-poor stars would lead to an overestimate of the apparent chromospheric activity. \citet{1998MNRAS.298..332R} showed that metal-poor stars display systematically higher apparent activity levels at a given age, so that an activity--age relation built without any metallicity control would be biased. Similar behaviour was found for the H$\alpha$ line by \citet{2005A&A...431..329L} and \citet{2024MNRAS.532..563S}, who showed that the residuals of the relation shift systematically with metallicity and emphasised the need to account for it when using chromospheric lines as age proxies. More recently, \citet{2025ApJ...983L..31C} proposed a new age--activity--metallicity relation for solar-type stars, covering metallicities from $-$0.7 to 0.3, and found that including metallicity significantly improves the reliability of chromospheric ages.

In our sample the same trend is present: at a given age, stars with lower [M/H] exhibit higher activity (Figure. \ref{rca.fig}). We therefore include an explicit metallicity term in the models described below, rather than restricting the analysis to stars of solar composition, so that the shape of the activity--age relation is determined independently of the chemical composition of the sample. This is also necessary to investigate whether the relation bears any signature of the weakened magnetic braking phase, since a metallicity-dependent offset would otherwise be absorbed into the age dependence.

\begin{table*}
\centering
\caption{Stellar parameters and activity indices.}
\label{tab:table1}
\footnotesize
\setlength{\tabcolsep}{4pt}
\begin{tabular}{lcccccc}
\hline
\multicolumn{1}{c}{Gaia DR4} & $T_{\rm eff}$ (K) & $\log g$ & [M/H] & Age (Gyr) & $EW_{\rm Ca,8542}\, (\AA)$ & $\log_{10}(R^{ '}_{\rm Ca,8542})$ \\
\hline
5542302184765614208 & $5653$ & $4.43$ & $0.05$ & $5.304\pm0.841$ & $0.563\pm0.002$ & $-5.98\pm0.06$ \\
2264467909920626176 & $5828$ & $4.30$ & $0.09$ & $7.113\pm1.066$ & $0.575\pm0.004$ & $-6.71\pm0.59$ \\
2263155982093821312 & $5854$ & $4.42$ & $0.06$ & $3.776\pm1.625$ & $0.572\pm0.004$ & $-6.43\pm0.37$ \\
2268610663575750144 & $5874$ & $4.49$ & $0.06$ & $1.587\pm0.949$ & $0.553\pm0.004$ & $-5.75\pm0.07$ \\
2270338408661434240 & $5819$ & $4.44$ & $0.10$ & $1.942\pm1.644$ & $0.544\pm0.005$ & $-5.62\pm0.07$ \\
2270407952771897472 & $5823$ & $4.29$ & $0.01$ & $5.284\pm0.695$ & $0.576\pm0.002$ & $-7.08\pm0.94$ \\
2265414074036220928 & $5934$ & $4.52$ & $0.01$ & $0.617\pm0.442$ & $0.533\pm0.002$ & $-5.51\pm0.02$ \\
2265428019793611136 & $5958$ & $4.29$ & $-0.01$ & $3.655\pm1.951$ & $0.542\pm0.005$ & $-5.59\pm0.06$ \\
2269537345719612416 & $5938$ & $4.35$ & $0.03$ & $3.379\pm0.980$ & $0.558\pm0.002$ & $-5.86\pm0.05$ \\
5542778956188656384 & $5804$ & $4.35$ & $0.09$ & $4.923\pm1.086$ & $0.569\pm0.003$ & $-6.21\pm0.14$ \\
\hline
\end{tabular}
\end{table*}

\begin{table*}
\centering
\caption{Best-fit parameters of the power law (upper block) and of the piecewise linear model (lower block).}
\label{tab:table2}
\footnotesize
\renewcommand{\arraystretch}{1.02}
\setlength{\tabcolsep}{4pt}
\begin{tabular}{cccc}
\toprule
\multirow{2}{*}{\textrm{Power law}} & $A$ & $\beta$ & $\kappa$ \\
\cmidrule(lr){2-4}
 & $(2.378\pm0.004)\times10^{-6}$ & $-0.434\pm0.001$ & $(-5.87^{+0.04}_{-0.05})\times10^{-6}$ \\
\bottomrule
\end{tabular}

\vspace{0.4mm}

\begin{tabular}{cccccc}
\toprule
\multirow{2}{*}{\textrm{Piecewise linear}} & $\alpha_{\rm{early}}$ & $\alpha_{\rm{late}}$ & $R_{\rm{knee}}$ & $\kappa$ & $t_{0}$ (Gyr) \\
\cmidrule(lr){2-6}
 & $(-7.2\pm0.1)\times10^{-7}$ & $(-1.50\pm0.02)\times10^{-7}$ & $(1.59\pm0.01)\times10^{-6}$ & $(-6.16\pm0.05)\times10^{-6}$ & $2.44^{+0.03}_{-0.04}$ \\
\bottomrule
\end{tabular}
\end{table*}

We first described the relations using a two-segment model, i.e., a piecewise model that consists of two linear functions, as would be expected if the rate at which activity decays changes at some characteristic age. Such a possibility is plausible, since previous studies have proposed possible physical mechanisms (e.g., weakened magnetic braking or core--envelope coupling) that can affect the rotational evolution \citep{2016Natur.529..181V, 2020A&A...636A..76S} and have adopted different models (e.g., polynomial or ``L''-shaped) to describe the evolution of stellar activity \citep{2008ApJ...687.1264M,2019ApJ...887...84Z,2013A&A...551L...8P}.
We therefore modeled the relations using a piecewise linear function
that includes the same metallicity term:
\begin{equation}
\label{eq:piecewise}
\begin{split}
R_{\rm Ca, 8542}^{'}(t, \rm{[M/H]}) &= R_{\rm knee} + \kappa\,[\mathrm{M}/\mathrm{H}]\\
&\quad + \begin{cases}
\alpha_{\rm early}\,(t - t_{0}), & t \leq t_{0},\\[3pt]
\alpha_{\rm late}\,(t - t_{0}),  & t > t_{0}.
\end{cases}
\end{split}
\end{equation}
where $t$ is the stellar age in Gyr,
$R_{\rm{Ca, 8542}}^{'}(t, \rm{[M/H]})$ is the activity index corresponding to the
\caii $\lambda\lambda \,8542$ line core,
$\alpha_{\rm early}$ and $\alpha_{\rm late}$ are the activity  decay
slopes of the young ($t \leq t_{0}$) and old ($t > t_{0}$) stellar
populations,
$R_{\rm knee}$ is the activity level at the knee age $t_{0}$, i.e., the two segments meet continuously at $(t_{0}, R_{\rm knee})$. 
$\kappa$ is the metallicity coefficient. We assumed a uniform prior, and the posterior was sampled with the Markov chain Monte Carlo (MCMC) sampler based on the Python package \texttt{emcee} \citep{2013PASP..125..306F}. The final results are given in Fig. \ref{rca.fig}, Table \ref{tab:table2}, and Figure. \ref{post_rca.fig}. The knee falls at about 2.44 Gyr, and the rate at which the $EW$ changes drops by a factor of about four beyond it: the chromospheric emission decreases rapidly at young ages and much more slowly for older stars.

Such a knee is intriguing, since it falls just around the age interval in which weakened magnetic braking is expected to set in for solar-type stars. \citet{2016Natur.529..181V} found that old field stars rotate unexpectedly fast and suggested that the braking weakens at roughly 4 Gyr, whereas the spectropolarimetric comparison of HD 76151 (2.6 Gyr) and 18 Sco (3.7 Gyr) by \citet{2022ApJ...933L..17M} placed the transition between 2.6 and 3.7 Gyr and attributed it to a reorganisation of the large-scale magnetic field. A change in the field topology would affect the mass-loss rate and the wind torque \citep{2015ApJ...814...99R} and, through the dynamo, the level of chromospheric activity as well \citep{2021ApJ...921..122M, 2022ApJ...933L..17M}; a knee slightly below this age interval would therefore be a natural consequence of such a transition. A temporary stalling of the spin-down, of the kind observed in open clusters, cannot be responsible for the knee, because for solar-mass stars the stalling ends before about 1 Gyr \citep{2018ApJ...862...33A, 2019ApJ...879...49C, 2020ApJ...904..140C}, well before the knee.

However, we further found that a single power law could also describe the activity--age relation properly. To quantify such relation, we further use the formula written as
\begin{equation}
    R_{\rm{Ca, 8542}}^{'}(t, [\rm{M/H}]) = A\,t^{\beta} + \kappa\,{\rm [M/H]},
\end{equation}
where $t$ is the stellar age in Gyr, $A$ is the normalisation factor, i.e. the value of $R_{\rm{Ca, 8542}}^{'}$ at $t = 1$ Gyr, $\beta$ is the power-law exponent, and $\kappa$ is the metallicity coefficient. Best-fit results are given in Fig. \ref{rca.fig}, Table \ref{tab:table2}, and Fig. \ref{post_rca.fig}.

The Bayesian information criterion of the two models (with $\Delta{\rm BIC}\simeq 735$) suggests that the power law model is strongly favoured. The power-law exponent is similar to that of \cite{2018A&A...619A..73L}. The piecewise function therefore adds additional parameters without improving the description of the data, which do not require a break. We conclude that a single power law, once the metallicity dependence is accounted for, is sufficient to describe the activity--age relation of solar twins, and that no significant imprint of the weakened magnetic braking phase can be identified in the chromospheric activity of our sample. This is consistent with the classical Skumanich-type behaviour reported for solar twins by \citet{2018A&A...619A..73L}, and with the finding of \citet{2021ApJ...921..122M} that the activity of $\rho$ CrB continues to decline smoothly while its rotation slows down, i.e., that evolution of activity and rotation is not strictly coupled. The coincidence between the knee point and the age of the weakened magnetic braking transition, although suggestive, can only be tested with a larger sample, more precise ages, or activity indicators that respond more directly to the magnetic field topology.

\section{Summary}
\label{sec:sum}

In this work, using \emph{Gaia} RVS spectra, we measured the activity levels of the cores of the \caii $\lambda\lambda \,8542$ line for 6594 solar twins and construct the $R_{\rm{Ca, 8542}}^{'}$--age relations.
Our results show that the relation can be described by a single power law once a metallicity term is included. Moreover, stars with lower metallicity show systematically higher activity at a given age.
A piecewise linear model yields knees at 2.44 Gyr, which is close to the transition (2.6--3.7 Gyr) between the normal and weakened magnetic braking phases reported by \citet{2022ApJ...933L..17M}.
However, a model comparison based on the Bayesian information criterion strongly favours the single power law ($\Delta{\rm BIC}\simeq 735$), and the two models predict relations that differ by far less than the dispersion of the data.
We therefore conclude that a simple power law is sufficient to describe the evolution of the chromospheric activity of solar twins, and that the data do not provide significant evidence for an imprint of the weakened magnetic braking phase on the activity--age relation.

%Similar results have been proposed for the pure chromospheric activity indices $R_{\rm{Ca, 8542}}^{'}$.

%%%%%%%%%%%%%%%%%%%%%%%%%%%%%%%%%%%%%%%%%%%%%%%%%%%%%%%%%%%%%%
%\section{Conclusions}

%%%%%%%%%%%%%%%%%%%%%%%%%%%%%%%%%%%%%%%%%%%%%%%%%%%%%%%%%%%%%%
\begin{acknowledgements}

This work was supported by National Natural Science Foundation of China (NSFC) under grant Nos. 12588202/12673041/12273057, the National Key Research and Development Program of China (NKRDPC) under grant number 2023YFA1607901, the Strategic Priority Program of the Chinese Academy of Sciences under grant number XDB1160302, and science research grants from the China Manned Space Project. J.F.L. acknowledges support from the New Cornerstone Science Foundation through the New Cornerstone Investigator Program and the XPLORER PRIZE. C.J.Z. acknowledges support from China Postdoctoral Science Foundation under grant number 2025M783229. Z.X.L. acknowledges support from the National Natural Science Foundation of China (NSFC 12403051), and Natural Science Foundation of Fujian Province (2024J01902).
\end{acknowledgements}

% Please note that we have included the references below in
% order to compile the document, but we ask you to:
\bibliography{ref}{}
\bibliographystyle{aa}

% %%%%%%%%%%%%%%%%%%%%%%%%%%%%%%%%%%%%%%%%%%%%%%%%%%%%%%%%%%%%%%
% Example below of non-structurated natbib references  
% To use the v8.3 macros with this form of composition of bibliography,
% the option "bibyear" should be added to the command line
% "\documentclass[bibyear]{aa}".
% %%%%%%%%%%%%%%%%%%%%%%%%%%%%%%%%%%%%%%%%%%%%%%%%%%%%%%%%%%%%%%

% \begin{thebibliography}{}

%   \bibitem[1966]{baker} Baker, N. 1966,
%       in Stellar Evolution,
%       ed.\ R. F. Stein,\& A. G. W. Cameron
%       (Plenum, New York) 333

%    \bibitem[1988]{balluch} Balluch, M. 1988,
%       A\&A, 200, 58

%    \bibitem[1980]{cox} Cox, J. P. 1980,
%       Theory of Stellar Pulsation
%       (Princeton University Press, Princeton) 165

%    \bibitem[1969]{cox69} Cox, A. N.,\& Stewart, J. N. 1969,
%       Academia Nauk, Scientific Information 15, 1

%    \bibitem[1980]{mizuno} Mizuno H. 1980,
%       Prog. Theor. Phys., 64, 544
   
%    \bibitem[1987]{tscharnuter} Tscharnuter W. M. 1987,
%       A\&A, 188, 55
  
%    \bibitem[1992]{terlevich} Terlevich, R. 1992, in ASP Conf. Ser. 31,
%       Relationships between Active Galactic Nuclei and Starburst Galaxies,
%       ed. A. V. Filippenko, 13

%    \bibitem[1980a]{yorke80a} Yorke, H. W. 1980a,
%       A\&A, 86, 286

%    \bibitem[1997]{zheng} Zheng, W., Davidsen, A. F., Tytler, D. \& Kriss, G. A.
%       1997, preprint
% \end{thebibliography}

%%%%%%%%%%%%%%%%%%%%%%%%%%%%%%%%%%%%%%%%%%%%%%%%%%%%%%%%%%%%%%%
% Appendices must be placed after   \end{thebibliography}
% They will be placed automatically on a new page.
%%%%%%%%%%%%%%%%%%%%%%%%%%%%%%%%%%%%%%%%%%%%%%%%%%%%%%%%%%%%%%%

\end{document}